\documentclass[fleqn,usenatbib]{mnras}

\usepackage{newtxtext,newtxmath}

\usepackage[T1]{fontenc}
\usepackage[normalem]{ulem} 
\usepackage{soul}

\DeclareRobustCommand{\VAN}[3]{#2}
\let\VANthebibliography\thebibliography
\def\thebibliography{\DeclareRobustCommand{\VAN}[3]{##3}\VANthebibliography}

\usepackage{graphicx}	
\usepackage{amsmath}	

\def\apjl{ApJL}
\def\aap{A\& A}

\def\apjs{ApJS}

\def\alamenos#1{$^{-#1}$}

\newcommand{\eff}{{\epsilon_\mathrm{ff}}}    %

\newcommand{\Mgas}{M_\mathrm{gas}}    %

\newcommand{\Msun}{$M_\odot$}    %
\newcommand{\SFR}{{\rm SFR}}

\newcommand{\SigmaSFR}{\Sigma_{\rm {SFR}}}
\newcommand{\Sigmagas}{\Sigma_{\rm gas}}

\newcommand{\tauff}{\tau_{\rm ff}}

\title[The SF law in filamentary clouds]{The single-cloud star formation law: a natural consequence of the filamentary structure of molecular clouds}

\author[K. Gutiérrez-Dávila et al.]{
Karla Gutiérrez-Dávila,$^{1}$\thanks{E-mail: k.gutierrez@irya.unam.mx} Javier Ballesteros-Paredes,$^{1}$
Lee W. Hartmann$^{2}$,
Carlos Román-Zúñiga$^3$,
\newauthor Manuel Zamora-Avilés$^4$, and José Franco$^5$
\\
$^{1}$Universidad Nacional Autónoma de México, Campus Morelia. Instituto de Radioastronom\'ia y Astrof\'isica. PO Box 3-72. 58090. Morelia, Michoac\'an, M\'exico
\\
$^{2}$Dept. of Astronomy, University of Michigan, 1085 S. University Ave, Ann Arbor, MI 48109, USA
\\
$^{3}$Instituto de Astronom\'ia UNAM, Ensenada, Baja California 22860, Mexico
\\
$^4$ Instituto Nacional de Astrof\'isica, \'Optica y Electr\'onica, Luis E. Erro 1, 72840 Tonantzintla, Puebla, M\'exico
\\
$^{5}$Universidad Nacional Autónoma de México, Instituto de Astronomía, A.P. 70-264, 04510, Ciudad de México, México\\
}

\date{Accepted XXX. Received YYY; in original form ZZZ}

\pubyear{\the\year{}}

\begin{document}
\label{firstpage}
\pagerange{\pageref{firstpage}--\pageref{lastpage}}
\maketitle

\begin{abstract}

The origin of the observed correlations between star formation rate column density, $\Sigma_{\rm SFR}$, and gas column density, $\Sigma_{\rm gas}$ (Kennicutt–Schmidt relations), from galactic disks to molecular cloud cores, remains debated. Their form depends on the spatial scale and analysis method used. We show that relations derived from cumulative measurements of gas and protostars in molecular clouds can be dominated by cloud structure. Since protostars concentrate in the densest regions, cumulative measurements from high to low column densities yield nearly constant protostar counts while the enclosed gas mass increases. Consequently, $\Sigma_{\rm SFR}$ is mainly determined by the enclosed area, whereas $\Sigma_{\rm gas}$ follows the cloud mass–area relation. Thus, these correlations may reflect geometrical effects rather than local star formation physics, as commonly assumed. For filamentary structures, where $M_{\rm gas}\propto A^{1/2}$, this produces $\Sigma_{\rm SFR}\propto\Sigma_{\rm gas}^2$ and an apparently constant star formation efficiency per free-fall time, $\epsilon_{\rm ff}$. We demonstrate this analytically and using observations of Orion A. We further show that free-fall time estimates are similarly governed by cloud geometry, questioning their use in determining star formation efficiencies. Caution is therefore needed when interpreting star formation laws derived from cumulative measurements.
\\

\end{abstract}





\section{Introduction}

Understanding the relation between the star formation rate (SFR) and the gas content of galaxies and molecular clouds remains a central problem in astrophysics. Since the seminal {proposition of the dependence of SFR on gas volume density by \citet{Schmidt59} and its observational modification to gas column densities} by \citet{Kennicutt98}, numerous studies have attempted to establish a universal relation between the rate of star formation per unit area, $\Sigma_{\rm SFR}$ and the gas column density, $\Sigma_{\rm gas}$.  These {correlations}, commonly referred to as Kennicutt--Schmidt (KS) {relationships}, are often interpreted as reflecting fundamental physical processes governing star formation.

In nearby molecular clouds, where individual protostars can be resolved, a variety of KS-like relations have been reported. These include linear correlations between the number of protostars and the mass of dense gas \citep{Lada+10}, as well as single-cloud power-law relations of the form $\Sigma_{\rm SFR} \propto \Sigma_{\rm gas}^{\beta}$ with $\beta \sim 2$ \citep[e.g.,][]{Lombardi+14, Zari+16, Pokhrel+21} \citep[although some regions show different behavior;][]{Lada+17}. There is some indication of a change in slope near a column density of $\sim$120~\Msun$~{\rm pc}^{-2}$ \citep{Lada+10, Heiderman+10, Roman-Zuñiga+26} although it is contested whether this can be interpreted as a threshold for star formation \citep[e.g.,][]{Burkert_Hartmann13, Evans+14}.

Some studies have interpreted the apparent universality of star formation efficiencies as evidence that star formation is regulated by magnetized supersonic turbulence and/or stellar feedback \citep[e.g.,][]{Franco+94, Krumholz_McKee05, Federrath_Klessen12, Padoan+12, Federrath15,Kim+21, Franco+25}.
However, in the context of the single-cloud star formation law, as we argue below, this correlation may instead arise from geometrical and methodological effects, rather than from a direct physical dependence between star formation and gas column density.

In this paper, we show that reported power-law correlations in single-cloud studies between the 
the inferred mean column density of star formation $\Sigma_{\rm SFR}$ and the mean column density of gas $\langle\Sigma_{\rm gas}\rangle$, as well as the apparent constancy of the efficiency per free-fall time at lower column densities,
can arise as a {logical} consequence of geometrical effects combined with cumulative measurements, without requiring a direct physical dependence between star formation and gas column density. 

We follow the procedure by \citet{Pokhrel+21}, who estimated the star formation rates and gas mass using  cumulative measurements, i.e., by counting the number of protostars and the gas mass analyzing a single cloud at different column density contours, and by integrating their mass and number of protostars at each contour.  In particular, we demonstrate that either the power-law indices close to $\beta \sim 2$ as well as the constancy of $\eff$ with $\langle\Sigmagas\rangle$ emerge generically in clouds where the enclosed gas mass $M$ scales with the area $A$ as $M_{\rm gas} \propto A^{1/2}$, a behavior expected for filamentary structures. We support this interpretation both analytically and using observational data from the Orion A molecular cloud, combining column density maps with recent catalogs of young stellar objects. In \S ~\ref{sec:geometry} we present the geometric framework underlying the cumulative measurements in single-cloud studies. In \S~\ref{sec:data}  we describe the observational data, followed by the results in \S\ref{sec:results}  and their implications in Section \S\ref{sec:discussion2}.


\section{Cumulative measurements and geometrical effects}\label{sec:geometry}

Attempts to derive KS relations in nearby molecular clouds usually estimate the star formation rate from counts of  protostars (Class 0 and I objects), as their estimated short lifetimes ($\tau_{\rm PS} \approx 0.5$~Myr) limit the distance they can disperse from their regions of formation. 
One method to derive the star formation rate uses counts of the number of protostars $N_{\rm PS}$ enclosed within regions defined by column density contours {\citep[e.g., ][]{Pokhrel+21, 
Lada+10}}. Each contour defines an area $A$ containing $N_{\rm PS}(A)$, along with the enclosed gas mass $M_{\rm gas}(A)$. The cumulative star formation rate column density is then estimated as
\begin{equation}
\Sigma_{\rm SFR} = \frac{\Sigma_{\rm PS}}
{\tau_{\rm PS} } = \frac{m_{\rm PS}~N_{\rm PS}(A)}{A~\tau_{\rm PS}},
\label{eq:sigmasfr1}
\end{equation}
where $m_{\rm PS}$ is the average mass of the protostars. {In the absence of more precise information, one can assume} constant values of $\tau_{\rm PS}$ and $m_{\rm PS}$, such that $\Sigma_{\rm SFR} \propto N_{\rm PS}/A$. Similarly, the average gas column density is calculated from the
enclosed gas mass,
\begin{equation}
 \langle\Sigma_{\rm gas}\rangle = \frac{M_{\rm gas}(A)}{A}.
 \label{eq:sigmagas}
\end{equation}

In general, protostars are strongly concentrated in the highest column density regions of molecular clouds. Previous works suggested the presence of a ``threshold'' for star formation  with extinctions of $A_V \gtrsim 7$, or $\Sigmagas \gtrsim 116-129
~M_\odot$~pc\alamenos2 \citep[e.g., ][]{Lada+10,Heiderman+10,Lada+13}. These results are reinforced by \citet{Evans+14}, who found that 77\% of the Class I sources are projected onto high extinction parts of the cloud. As a consequence, the cumulative number of protostars rapidly approaches a constant value as the column density contour is lowered, since regions of lower column density do not contribute additional newly formed stars. That is, below a certain average column density,
\begin{equation}
N_{P}(A) \approx \mathrm{constant}.
\label{eq:npconstant}
\end{equation}

\begin{figure}
    \centering
    \includegraphics[width=0.9\linewidth]{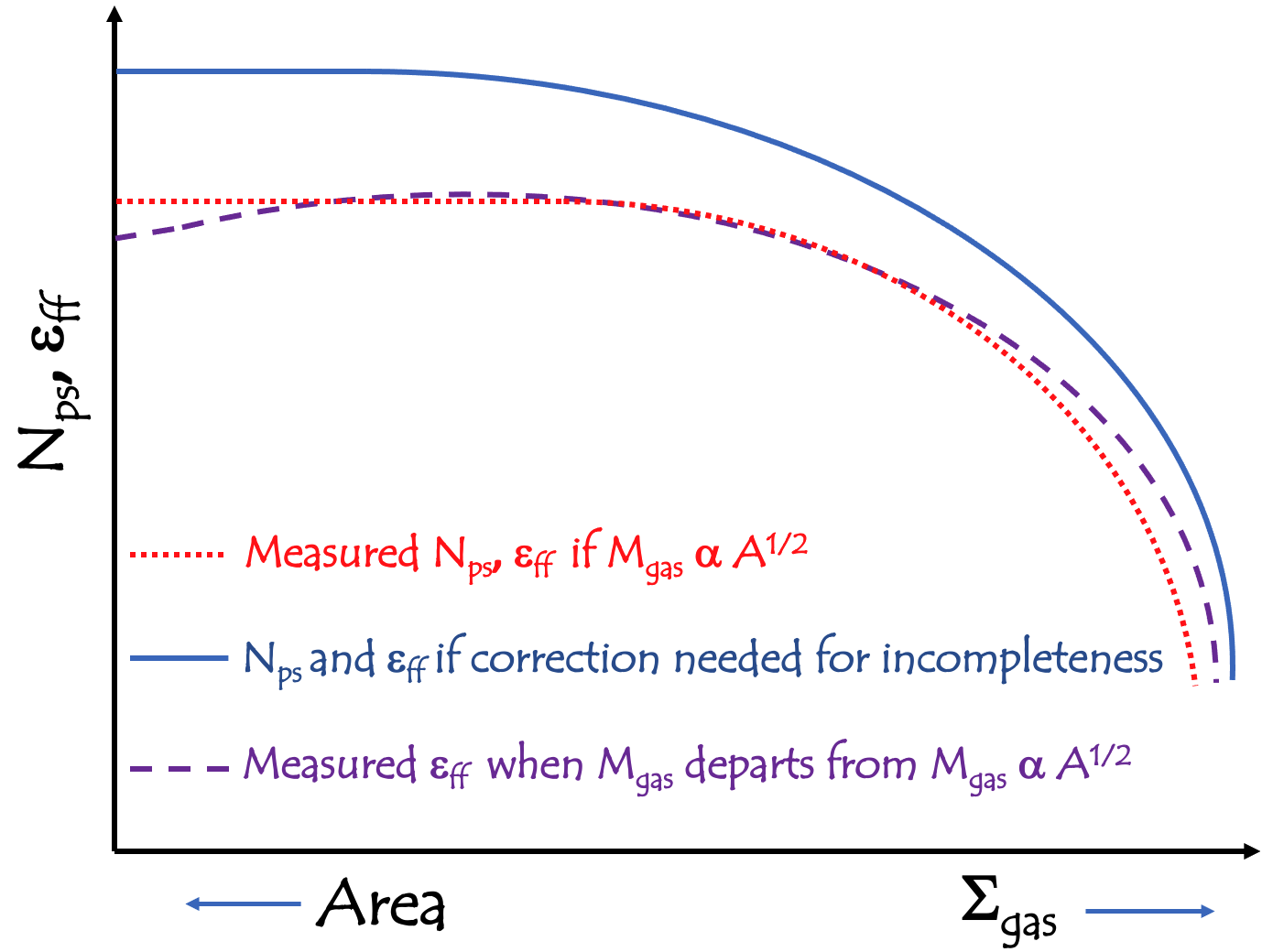}
    \caption{Schematic example of the cumulative number of protostars as a function of $A$ (or column density $\Sigma_{\rm gas}$), and the results for the efficiency of star formation per free-fall time $\epsilon_{\rm ff}$. }
    \label{fig:schematic}
\end{figure}

To make the picture clear, in Fig.~\ref{fig:schematic} we draw schematically with a dotted red line the counted number of protostars as a function of the column density (running from left to right) or the area of the contour we considered to take our measurements (running from right to left). This type of exercise has been already performed, e.g., by \citet[][see their Fig.~22]{Lombardi+14}.  In principle, this number is incomplete, since some highly embedded protostars may be missing from our counts. Thus, the actual number of protostars is represented by the solid line. 

Now, in the regime where the column density contour is low enough such that all the stars are contained, the definition of the star formation rate column density (eq.~\ref{eq:sigmasfr1}) depends only on the enclosed area of the cloud,
\begin{equation}
  \Sigma_{\rm SFR} \propto A^{-1},
  \label{eq:sigmasfr_area}
\end{equation}
rather than on the local gas properties. In contrast, the gas mass enclosed within a given area depends on the internal structure of the molecular cloud. To understand this, let us first assume a general mass-size relation for a single cloud analyzed at different column density contours,
\begin{equation}
 M_{\rm gas}(A) \propto A^{\alpha},
 \label{eq:mgas_area}
\end{equation}
%
Under this condition, the mean gas column density behaves as
\begin{equation}
\langle\Sigma_{\rm gas}\rangle \propto A^{\alpha - 1}
\label{eq:sigmagas_a}
\end{equation}
Combining equations (\ref{eq:sigmasfr_area}) and (\ref{eq:sigmagas_a}), we find that in the regime where the number of protostars is approximately constant (eq. \ref{eq:npconstant}),
%
\begin{equation}
 \Sigma_{\rm SFR} \propto \langle\Sigma_{\rm gas}\rangle^{1/(1-\alpha)} .
 \label{eq:sigmageneral}
\end{equation}
Now, in the particular case of molecular clouds having filamentary morphologies \citep[e.g., ][]{Andre+14}, the mass can grow with the size, i.e., $\alpha \sim 1/2$ if the geometry dominates the intrinsic variation of column densities.
In this case, eq.~(\ref{eq:sigmageneral}) reduces to
\begin{equation}
\Sigma_{\rm SFR} \propto \langle\Sigma_{\rm gas}\rangle^{2}\,,
\label{eq:sigma2}
\end{equation}
which is the star formation law found by \citet{Pokhrel+21}. 

\citet{Pokhrel+21} also computed the efficiency per free-fall time, $\epsilon_{\rm ff}$, which is nearly constant below a certain column density value for every cloud. Now, we will demonstrate that the apparent constancy of the efficiency per free-fall time is also biased by the methods used and geometrical factors of molecular clouds. So, the definition of $\epsilon_{\rm ff}$ is
\begin{equation}
    \epsilon_{\rm ff} = \frac{\rm SFR}{M_{\rm gas}/\tauff}\,,
    \label{eq:pokhrel_eff}
\end{equation}
where the free fall time is computed assuming spherical geometry\footnote{ As a matter of caution, 
notice that, for filamentary structures, the free-fall timescale is typically longer than the three-dimensional free-fall time, by a factor that depends on the aspect ratio of the filament \citep{Pon+12, Clarke_Whitworth15, Zamora-Aviles+26}, which in turn, will imply larger values of $\eff$.},  $\tau_{\rm ff} \propto \rho^{-1/2}$. Following \citet{Pokhrel+21}, 
\begin{equation}
    \tau_{\rm ff} \propto \rho^{-1/2} \propto  \left(\frac{\langle\Sigma_{\rm gas}\rangle}{A^{1/2}}\right)^{-1/2} ,
\end{equation}
which, in the filamentary regime, $\Mgas\propto A^{1/2}$, implies  
\begin{equation}
    \tau_{\rm ff} \propto \left(\frac{M_{\rm gas}}{A}~\frac{1}{A^{1/2}}~ \right)^{-1/2} 
    \propto ~ \left(\frac{1}{A}~ \right)^{-1/2}= ~ A^{1/2}\,,
\end{equation}
so, as a result, $M_{\rm gas} / \tau_{\rm ff} \propto 1$, and thus
\begin{equation}
    \epsilon_{\rm ff} \propto \SFR \propto N_{\rm PS} .
    \label{eq:epsilon-Nps}
\end{equation}
Equation (\ref{eq:epsilon-Nps}) shows that, for a cloud with $M_{\rm gas}\propto A^{1/2}$, the inferred efficiency per free-fall time is proportional to the cumulative number of protostars, $\epsilon_{\rm ff}\propto N_{\rm PS}(A)$. Thus, at column densities low enough that the cumulative protostar counts have become approximately constant, $\epsilon_{\rm ff}$ will also appear to be constant. This behavior follows from the combination of the saturation of the protostar counts and the mass–area relation, rather than from an intrinsic constancy of the star formation efficiency. The slight decline in $\epsilon_{\rm ff}$ at low $\langle\Sigma_{\rm gas}\rangle$, which is illustrated by the dashed line in Fig.~\ref{fig:schematic}, is intended to represent small departures from the relation $M_{\rm gas}\propto A^{1/2}$ \citep[see also][Fig.~3]{Pokhrel+21}.


We notice that both relations, $\SigmaSFR\propto \langle\Sigmagas\rangle^2$ and $\eff\sim$ cst, arise without invoking any local physical dependence between star formation and gas column density. Instead, it is a direct consequence of (i) the cumulative nature of the measurements, (ii) the spatial concentration of star formation in high-density regions, and (iii) the geometrical structure of the cloud. Similarly, at the column densities where the star formation is actually occurring, the decreasing cumulative number of protostars $N_{\rm PS}$ becomes important in setting the behavior of the KS relation, causing either $\Sigma_{\rm SFR}$ and $\eff$ to depend less strongly on the internal mass-size relation. 

\citet{Pokhrel+21} noted that $\eff$ decreased at high $\langle\Sigmagas\rangle$ (as sketched in Figure \ref{fig:schematic}), and suggested that this was due to incomplete detection of heavily embedded protostars. However, because $N_{\rm PS}$ is calculated as a sum proceeding from high to small column densities, it necessarily must be smaller at high densities. Accounting for incompleteness will only move the $N_{\rm PS}$ curve upward while keeping the same general shape .


These results derived from cumulative measurements demonstrate that the slope of single-cloud Kennicutt–Schmidt relations does not necessarily trace the underlying physics of star formation, as argued by \cite{Pokhrel+21}, but can instead be governed by geometrical and methodological effects. In particular, they show that the inference of a constant star formation efficiency per free-fall time is itself an artifact of cumulative counting, specifically, in the low-column density where the number of protostars adds relatively few additional protostars.

\section{Data and methodology}\label{sec:data}

Orion A provides an ideal laboratory due to its proximity, large spatial extent, and well-characterized stellar population, to test the possible geometrical origin of the single-cloud star formation relations discussed in \S\ref{sec:geometry}. In this section we briefly discuss our methodology, which is based on previous work, and in section \ref{sec:results}, we will test the conditions of filamentarity and protostar count saturation in the Orion A molecular cloud using cumulative measurements as a method to obtain the single-cloud K-S relation. Thus, we revisit the Orion A molecular cloud using column density maps and catalogs of protostars published previously by the VISTA Orion Survey Group \citep[VISION, ][]{Meingast+16}.


We used the VISION catalog of young stellar object (YSOs) presented by \citet{Grossschedl+19}. This catalog revisits previous samples, particularly those of \citet{Megeath+12, Megeath+16, Furlan+16}, and \citet{Lewis_Lada16}. The survey covers an area of $\sim950$ pc$^{2}$ in the near-infrared $J$, $H$, and $K_s$ bands. The final catalog contains 2980 YSO candidates, classified as 188 protostars (Class 0/I), 185 flat-spectrum sources, and 2607 pre-main-sequence stars with circumstellar disks. In this paper, we restrict our analysis to the 188 Class 0/I sources to focus on the youngest protostellar population.



We used the column density map of Orion A derived by \cite{Lombardi+14}, based on Herschel observations. The map is provided in terms of visual extinction, $A_V$, with an angular resolution of $ 30''$. The gas mass associated with each pixel is computed as
\begin{equation}
 M_{\rm pix} = \mu \, m_{\rm H} \, N({\rm H}_2) \, A_{\rm pix},
\end{equation}
where $\mu$ is the mean molecular weight, $m_{\rm H}$ is the mass of the hydrogen atom, $N({\rm H}_2)$ is the column density inferred from $A_V$, and $A_{\rm pix}$ is the physical area of the pixel. We adopted the procedure described in \cite{Lombardi+14} to derive the dust column density from the optical depth at $\lambda = 850~\mu $m, $\tau_{850}$, by fitting a linear conversion between $\tau_{850}$ and the $K-$band extinction $A_{\rm K}$ of the form $A_{\rm K} = \gamma~\tau_{850} + \delta$, where $\delta$ is related to calibration uncertainties of the Herschel map or/and in the intrinsic colours for the NICEST map. The coefficient is $\gamma = 1.0857 C_{2.2/\kappa_{850}}$, where $C_{2.2}$ is the extinction coefficient at $2.2~\mu$m and $\kappa_{850}$ is the opacity at $850~\mu$m. In our case, $\gamma \approx 2637.06$ mag. We use visual extinction, $A_{\rm V}$, to make our analysis compatible with previous studies \citep[e.g.,][]{Pokhrel+21}, using a conversion coefficient of $A_{\rm K}/A_{\rm V} = 0.112$. The details of the processing of the Orion~A map used in this work are described in \cite{Lombardi+14}.

The absolute conversion from dust optical depth to gas column density is subject to systematic uncertainties associated with the adopted dust opacity and extinction law
that can vary with environment. Indeed, \citet{Lombardi+14} found different values of $\gamma$ for Orion~A and Orion~B, $\gamma\simeq2640$ and 3460~mag, respectively, and discussed evidence that the submillimeter opacity can increase in dense regions. More recent opacity prescriptions for icy dust in dense molecular clouds, such as the KP5 model of \citet{Pontoppidan+24}, also differ from older dust models and can therefore modify the absolute gas column densities inferred from dust emission.
We emphasize, however, that the Orion A map adopted here has been calibrated empirically against the NIR extinction map by \citet{Lombardi+14},  and we find that the ratio of $\Sigmagas$ to $A_K$ in the KP5 model is similar.
In any case, a uniform change in the column density normalization would not affect our geometrical argument, although a column-density-dependent change in dust opacity could modify the inferred slopes.

Following common practice in the literature \citep[e.g.,][]{Lombardi+10, Lombardi+14, Pokhrel+21}, we define regions using column density contours. For a given  $A_{V, {\rm contour}}$, we select all pixels {that satisfy }
\begin{equation}
 A_V \geq A_{V,{\rm contour}}.
\end{equation}
Each contour defines a connected region with total area
\begin{equation}
 A(A_{V,{\rm contour}}) = \sum A_{\rm pix},
\end{equation}
where the sum runs over all selected pixels. Within each region, we compute the total gas mass,
\begin{equation}
    M_{\rm gas}(A) = \sum M_{\rm pix},
\end{equation}
and the total number of protostars
\begin{equation}
    N_{\rm PS}(A),
\end{equation}
obtained by counting all protostars located within the region. Because regions defined at lower contour include those at higher contours, both $M_{\rm gas}(A)$ and $N_{\rm PS}(A)$ are cumulative quantities.


For each contour, we then compute the star formation rate and gas column densities as described in equations \eqref{eq:sigmasfr1} and \eqref{eq:sigmagas}
%
%
%
%
where we have assumed that the star formation rate is proportional to the number of protostars for constant mean stellar mass and
lifetime (see equation \ref{eq:sigmasfr1} and discussion following),
\begin{equation}
  {\rm SFR} \propto N_{\rm PS}\,.
\end{equation}


\section{Results}
\label{sec:results}

\begin{figure}
    \centering
    \includegraphics[width=\columnwidth]{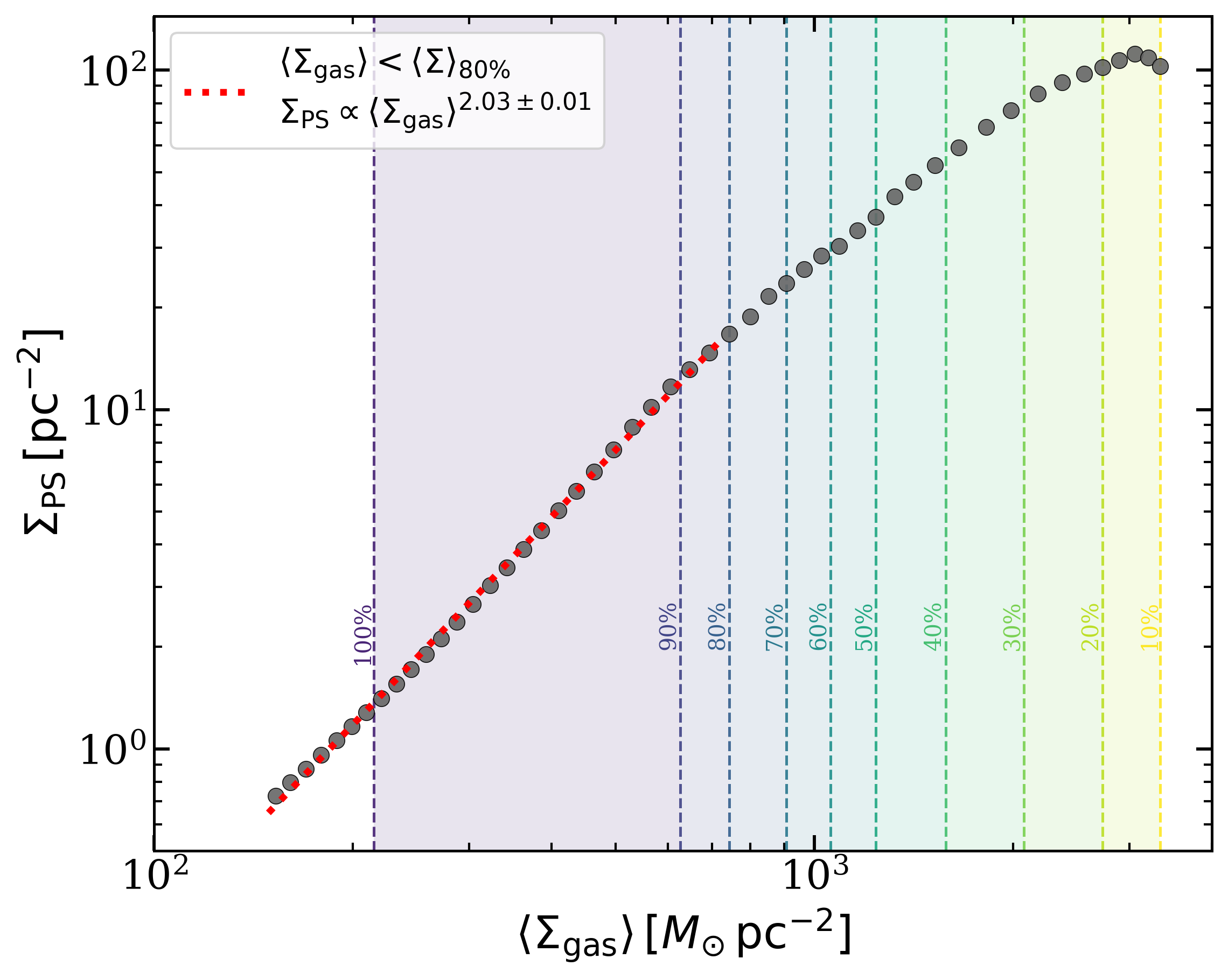}
    \caption{
Relation between the column density of protostars, $\Sigma_{\rm PS}$ (a proxy for the column density of star formation, $\SigmaSFR$), and the mean gas column density, $\langle\Sigma_{\rm gas}\rangle$, derived from integrated measurements above different column density contours in the Orion A molecular cloud. Shaded regions indicate column density contours that contain $100\%$, $90\%$, $80\%$, etc., of the total number of protostars, respectively. Each point corresponds to a region defined by a given extinction contour, with lower contours enclosing progressively larger areas. The red dashed line corresponds to a power-law fit of the form $\Sigma_{\rm PS} \, \propto \, \langle \Sigmagas \rangle^{\beta}$ below the column density contour enclosing $80 \%$ of the protostars, indicated as $\langle\Sigma\rangle_{80\%} = 743$ \Msun ${\rm pc}^{-2}$. The result of the power-law fit is $\beta = 2.03 \pm 0.01$. On the other hand, at mean column densities $ \langle\Sigmagas\rangle > \langle \Sigma \rangle_{80\%}$, we observe a shallower slope in the correlation (see text).}
    \label{fig:SigGAS_SigYSO}
\end{figure}

We now compute the mean mass column density $\langle\Sigmagas\rangle$, and the column density of star formation $\Sigma_{\rm PS}$. Both quantities are computed by integrating the total mass, or  the number of stars, respectively, above a given column density, and dividing by the corresponding area. In  Figure~\ref{fig:SigGAS_SigYSO} we show, thus, the $\Sigma_{\rm PS}-\langle\Sigmagas\rangle$ relation for the Orion A cloud.


\begin{figure}
    \centering
    \includegraphics[width=\columnwidth]{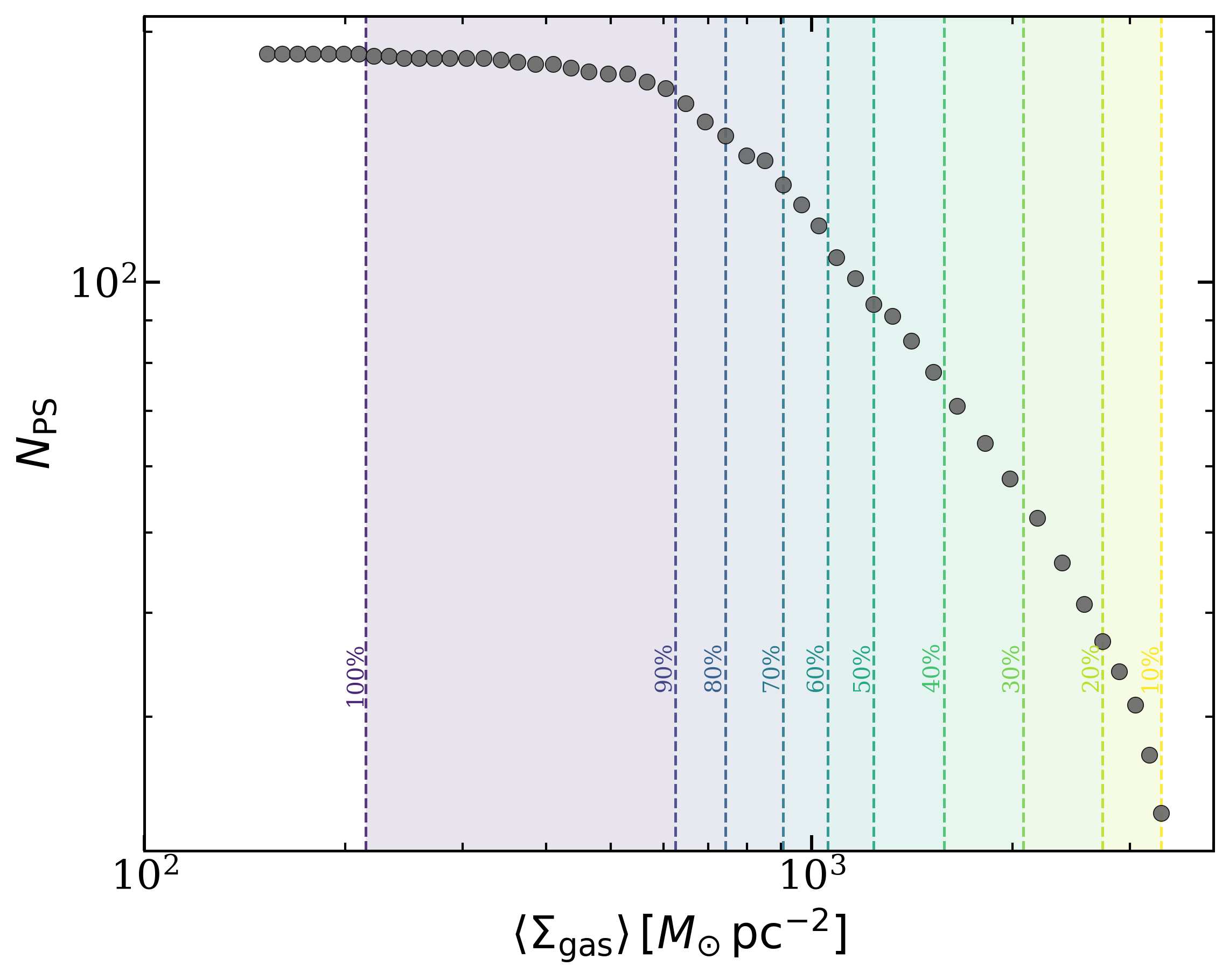}
   \caption{ Total number of protostars, $N_{\rm PS}$, 
   enclosed within contours producing a mean column density $\langle\Sigma_{\rm gas}\rangle$. As in Fig.~\ref{fig:SigGAS_SigYSO}, shaded regions indicate column density contours that contain a given percentage of the total number of protostars. From high column densities (small areas) to low (large areas), $N_{\rm PS}$ increases as progressively larger regions include additional objects. Below a characteristic mean column density, however, $N_{\rm PS}$ becomes approximately constant, indicating that most protostars are already contained within the highest density regions. This saturation demonstrates that, in this low-density regime, the inferred cumulative $\Sigma_{\rm SFR}$ is primarily controlled by the area of the region considered, rather than by the local gas properties, as claimed by \citet[][]{Pokhrel+21}}. 
    \label{fig:NysoAv}
\end{figure}

The data show a rough correlation with a slope of $\sim 2$, 
consistent with previous studies of Orion A and other nearby molecular clouds \citep[e.g.,][]{Lombardi+14,Pokhrel+21}. Below 
$\langle \Sigma\rangle_{\rm 80\%}=743\, M_{\odot} \, {\rm pc}^{-2}$, a power-law fit of the form 
$\Sigma_{\rm PS} \, \propto \, \langle \Sigmagas \rangle^{\beta}$ 
yields a good fit with $\beta = 2.03 \pm 0.01$\footnote{
We characterize the correlation between the cumulative star formation rate column density and the mean gas column density using a power-law model of the form $\Sigma_{\rm PS} = a \, \langle \Sigmagas \rangle^{b}$, where $b$ is the power-law index. The parameters are estimated by performing a linear least-squares fit in logarithmic space. Specifically, we fit the transformed relation $\log_{10}\Sigma_{\rm PS} = b\,\log_{10}\langle\Sigma_{\rm gas}\rangle + \log_{10}a$. The fit is performed using the \texttt{curve\_fit} routine from the \texttt{scipy.optimize} module. Only positive, finite data points satisfying the adopted mean column density range are included in the fit. The reported parameter uncertainties are obtained from the covariance matrix returned by the fitting routine.}.  
As expected in \S \ref{sec:geometry},the power-law behavior is present when  $N_{\rm PS} $ approaches a constant value, as demonstrated in Figure~\ref{fig:NysoAv} where we show the total number of protostars, $N_{\rm PS}(A)$, as a function of $\langle\Sigmagas\rangle$. We find that at high column densities, the number of protostars increases as progressively smaller column density contours are included. However, below a characteristic extinction, $N_{\rm PS}(A)$ does not vary significantly. This behavior indicates that most protostars are located within the region  corresponding to a mean column density $\langle\Sigma_{\rm gas}\rangle \sim$ $743$ $M_{\odot}\, {\rm pc}^{-2}$, 
and that lowering the contour does not significantly increase the enclosed protostellar population. This regime corresponds precisely to the situation described in \S~2, where the cumulative number of protostars saturates.

Our finding of $\langle \Sigma\rangle_{\rm 80\%} =743 \, M_{\odot} \, {\rm pc}^2$ is substantially higher than the inferred threshold column densities for star formation by \cite{Lada+10}, \cite{Heiderman+10}, and \cite{Evans+14}. However, any comparison of these results to ours must take into account the different methodologies that were used, which tend to yield higher column densities in our analysis, as discussed in \S 5.

\begin{figure}
    \centering
    \includegraphics[width=\columnwidth]{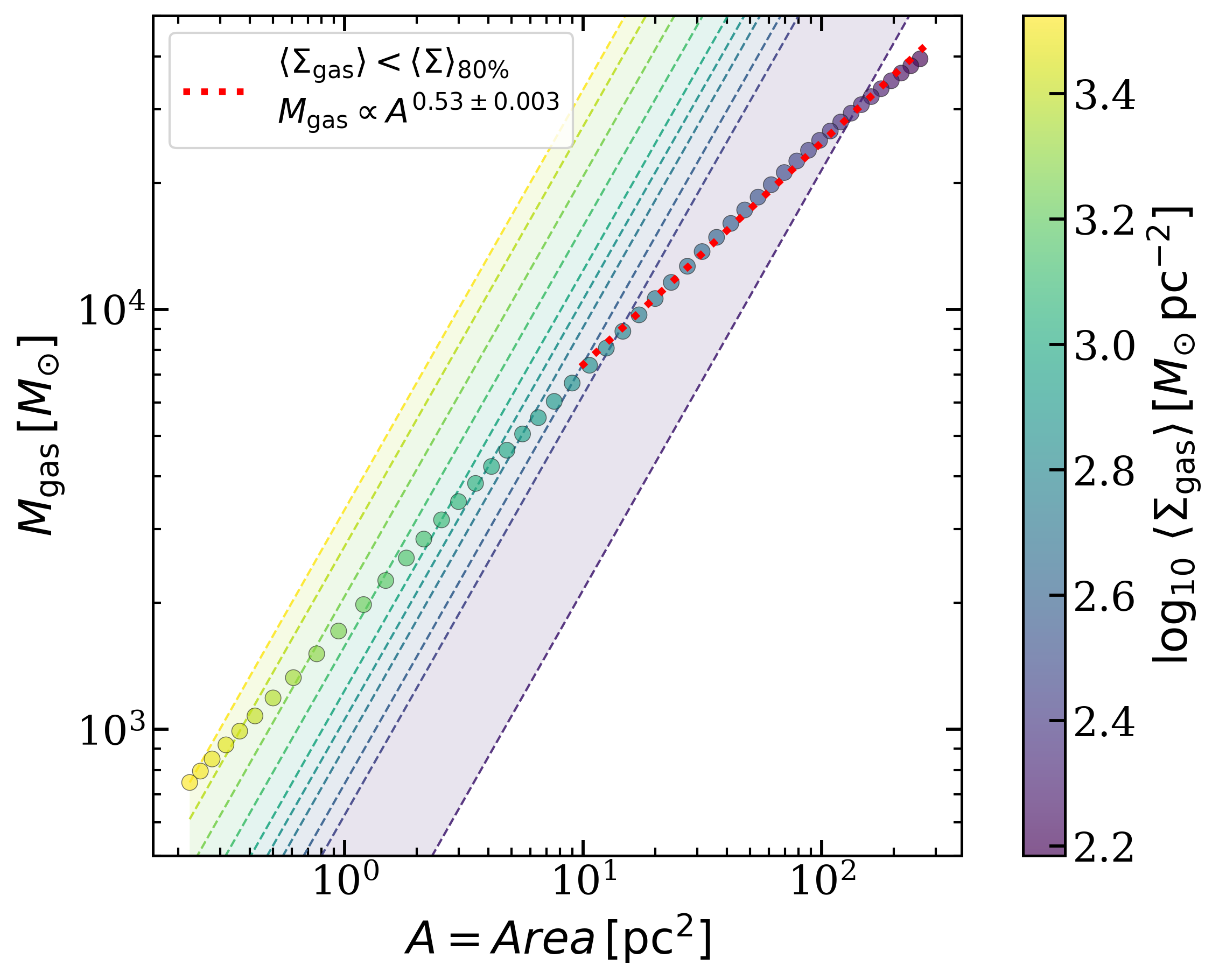}
\caption{
Total gas mass, $M_{\rm gas}$, enclosed within regions defined by column density contours, as a function of the corresponding area, $A$. As previously, shaded regions are delimited by constant values of $\langle \Sigma_{\rm gas}\rangle$ corresponding to contours that contain a given percentage of the total number of protostars (see Figure \ref{fig:NysoAv}). The red dotted line corresponds to a power-law fit of the form $M_{\rm gas} \, \propto \,  A^{0.53\pm 0.003}$, performed only in the range where the correlation between $\Sigma_{\rm PS}$ and $\langle \Sigmagas \rangle$ closely follows a power-law of the form $\Sigma_{\rm PS} \propto \langle \Sigmagas \rangle^{2}$ (see Fig. \ref{fig:SigGAS_SigYSO}), which is the range below the region enclosing $80\%$ of the total number of protostars. The fitted value of the power-law index, close to 1/2, is consistent with expectations for filamentary structures. This result, combined with the saturation of the protostar counts, naturally leads to the observed $\Sigma_{\rm SFR}$--$\langle\Sigma_{\rm gas}\rangle$ correlation.}
    \label{fig:Mgas_area}
\end{figure}

To further check whether the power law relation below $\langle\Sigmagas\rangle\sim~743~M_{\odot}~{\rm pc}^{-2}$ arises from the geometry of the cloud as suggested in \S \ref{sec:geometry}, in Figure~\ref{fig:Mgas_area} we show the relation between the total gas mass and the area enclosed within each column density contour. The colored dashed lines denote regions of constant column density, which enclose, from small to large areas, 10\%, 20\%, ... 90\%\ of the protostars. By performing a power-law fit to the data in the region $\langle \Sigma \rangle \leq \,$ 743$\, M_{\odot} \, {\rm pc}^2$, we found $M_{\rm gas} \propto A^{0.53\pm 0.003}$, quite close to 
\begin{equation}
  M_{\rm gas} \propto A^{1/2}, 
\end{equation}
as expected for filamentary clouds. This result shows that the specific power-law relation between star formation rate and gas column density can arise from  using cumulative measurements and the structure
of the cloud rather than local properties \citep[ e.g., turbulence or stellar feedback such as protostellar outﬂows, as claimed by][]{Pokhrel+21}.

\begin{figure}
    \centering
    \includegraphics[width=1.\linewidth]{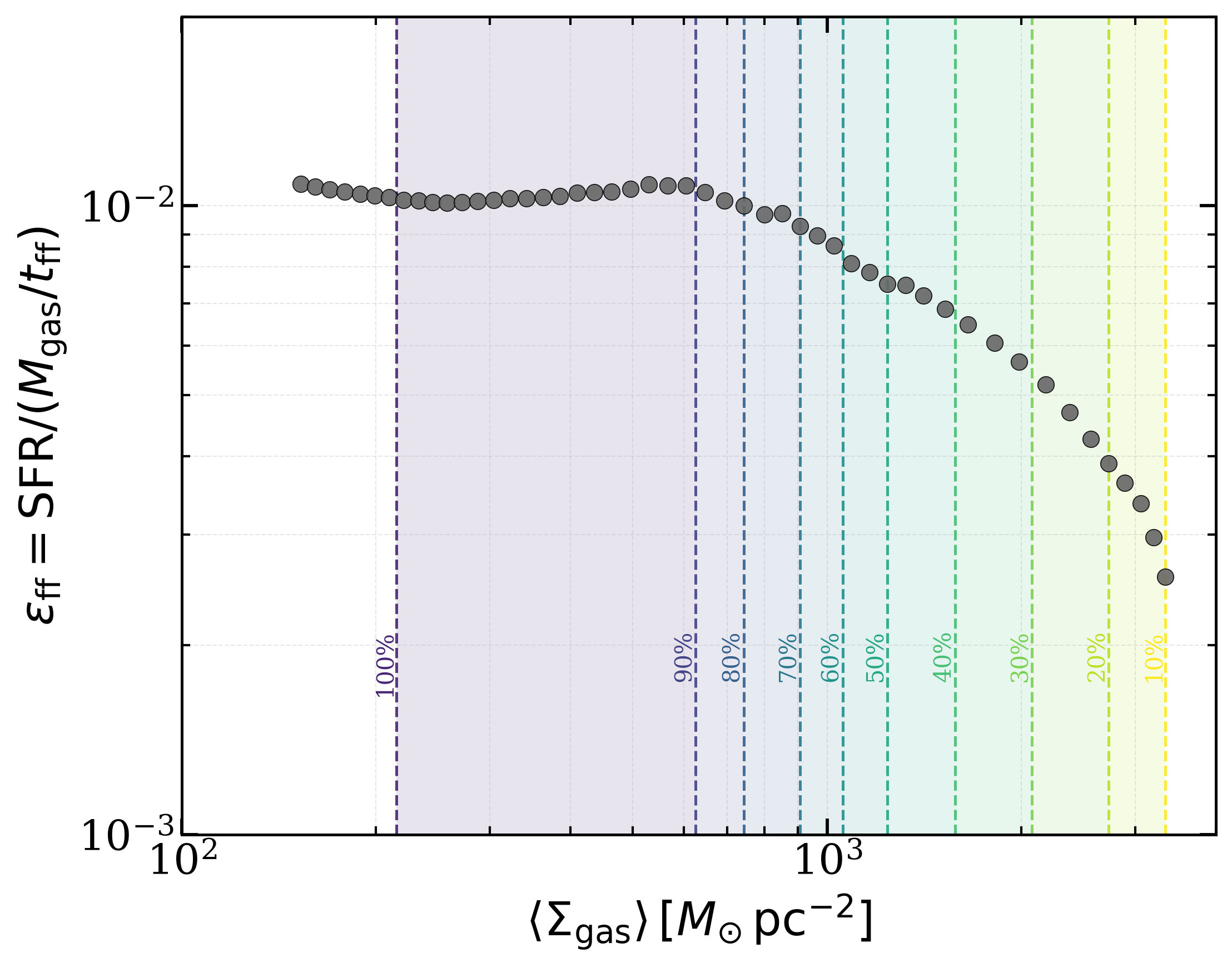}
    \caption{Efficiency per free-fall time (see eq. \eqref{eq:pokhrel_eff}) as a function of $\langle\Sigmagas\rangle$. The efficiency is approximately constant over the lower-\(\langle\Sigma_{\rm gas}\rangle\) regime, where the cumulative protostar counts are nearly saturated, and decreases at higher mean column densities, as qualitatively illustrated in Figure~\ref{fig:schematic}. the shaded regions represent }
    \label{fig:orioneps}
\end{figure}

Finally, in Figure \ref{fig:orioneps} we show the efficiency per free-fall time, as defined in equation (\ref{eq:pokhrel_eff}), with the free-fall time derived from  $\rho \propto \langle\Sigmagas\rangle / A^{1/2}$ as \cite{Pokhrel+21}, assuming a mean mass for the protostars of $0.5 \ M_{\odot}$ and a typical protostellar age of $0.5$~Myr. As expected, $\eff$ is roughly constant at lower column densities and falls off rapidly at higher $\langle\Sigmagas\rangle$.

%


\section{Discussion}\label{sec:discussion2}

The results presented in the previous section show that the correlation $\Sigma_{\rm SFR}\sim\Sigma^2_{\rm gas}$, as well as the claimed constancy of the efficiency per free-fall time ($\eff\sim$cst) within molecular clouds presented by \citet{Pokhrel+21} arise naturally from the combination of cumulative measurements and the internal structure of the cloud. Indeed, much of both results is controlled by regions with little or no active star formation, and thus, when considering those regions, the result becomes only a manifestation of the mass-size relation within a cloud\footnote{This relation is also known as the {\it intra-cloud} mass-size relation, to distinguish it from the cloud-to-cloud correlation, or {\it inter-cloud} correlation, first studied by \citet{Larson81}, when masses and sizes of different clouds are plotted.}. A more direct test of star formation laws would require measurements that better isolate the local gas properties in the immediate vicinity of star forming regions, rather than relying on cumulative quantities averaged over large areas. 
This can be done in a number of different ways; differential counts between consecutive column density contours \citep[e.g.][see their Fig.~2, see also \citealt{Heiderman+10, Evans+14}]{Lombardi+13}; or by directly measuring the density of the gas column at the position of each protostar \citep{Gutermuth+11, Roman-Zuñiga+26}. 

\begin{figure}
    \centering
    \includegraphics[width=1.\linewidth]{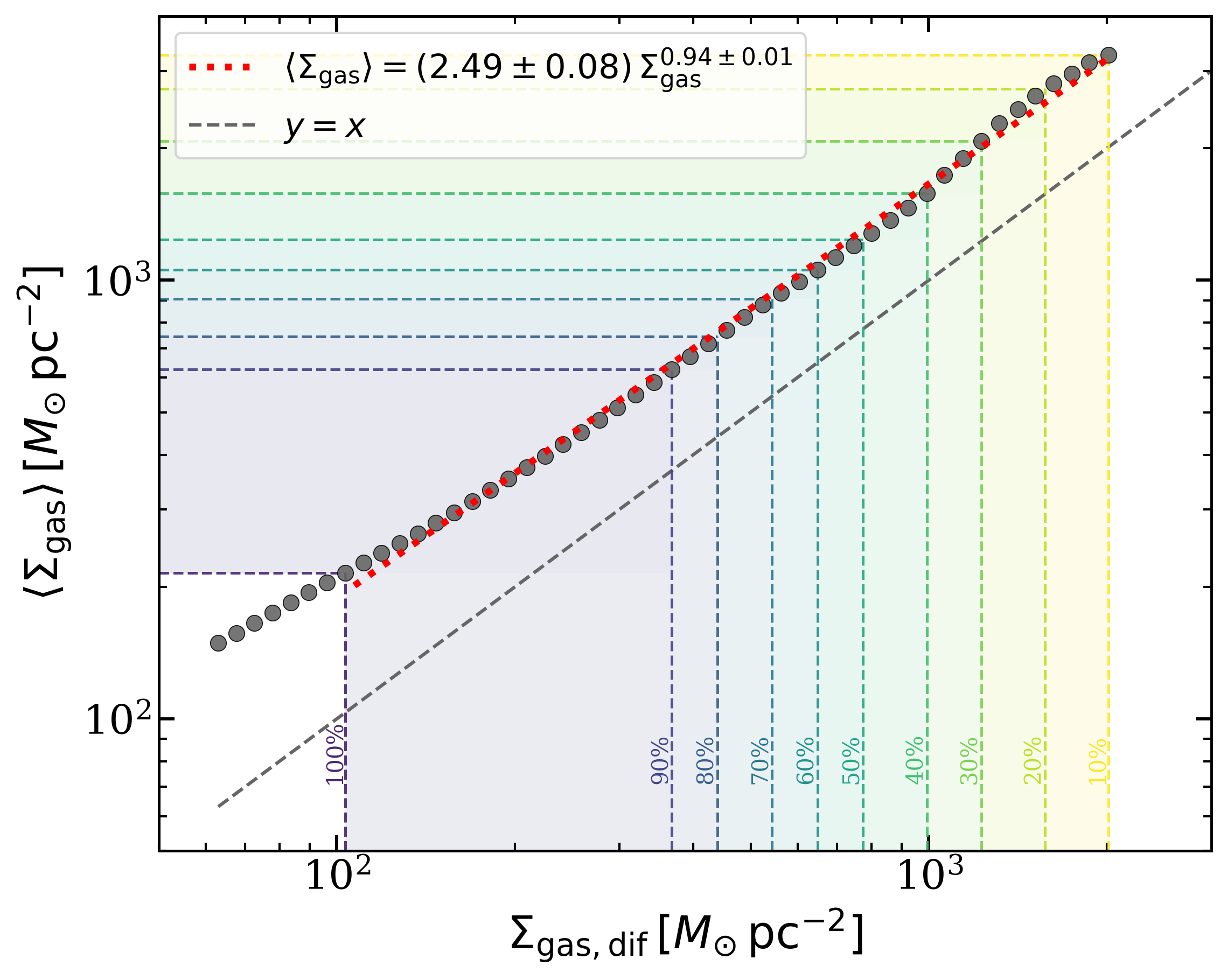}
    \caption{Correlation between the mean column density $\langle\Sigma_{\rm gas}\rangle$ within every isocontour and the differential column density value $\Sigma_{\rm gas}=dM_{\rm gas}/dA$ between consecutive isocontours. 
    As previously, shaded regions indicate column density contours containing a given percentage of the total number of protostars. The dotted red line represents a power-law correlation fit of the form $\langle\Sigma_{\rm gas}\rangle = a \, \Sigma_{\rm gas}^{b}$, where the proportionality constant is $a=2.49\pm0.08$ and $b=0.94\pm0.01$. For reference, we show the identity as the dashed grey line.}
    \label{fig:Sigma_vs_Sigma}
\end{figure}

When exploring the first method, it is important to recognize that the differential gas column density used in previous studies differs from the average gas column density used here.
Specifically, previous studies used
$\Sigmagas=dM / dA$, where $dM$ is the gas mass between two consecutive isocontours, and $dA$ the corresponding area {\color{magenta}\citep[e.g., ][]{Lada+13, Zari+16, Lada+17}}. In contrast,
$\langle \Sigmagas \rangle$ is defined by equation
\ref{eq:sigmagas}, and thus corresponds to the average over the entire area enclosed by a given isocontour. Consequently, by construction, $\Sigmagas \leq \langle\Sigmagas\rangle$.
To illustrate this difference, in Fig.~\ref{fig:Sigma_vs_Sigma} we compare $\langle\Sigma_{\rm gas}\rangle$ and $\Sigma_{\rm gas}$.
As shown in the figure, $\langle\Sigma_{\rm gas}\rangle$ is a factor $\sim 2.5$ larger than $\Sigma_{\rm gas}$.
Thus, our
$\langle \Sigma\rangle_{\rm 80\%}=743\, M_{\odot} \, {\rm pc}^{-2}$ corresponds to 
$\Sigmagas = 439 \, M_{\odot} \, {\rm pc}^{-2}$.

\begin{figure}
    \centering
    \includegraphics[width=\columnwidth]{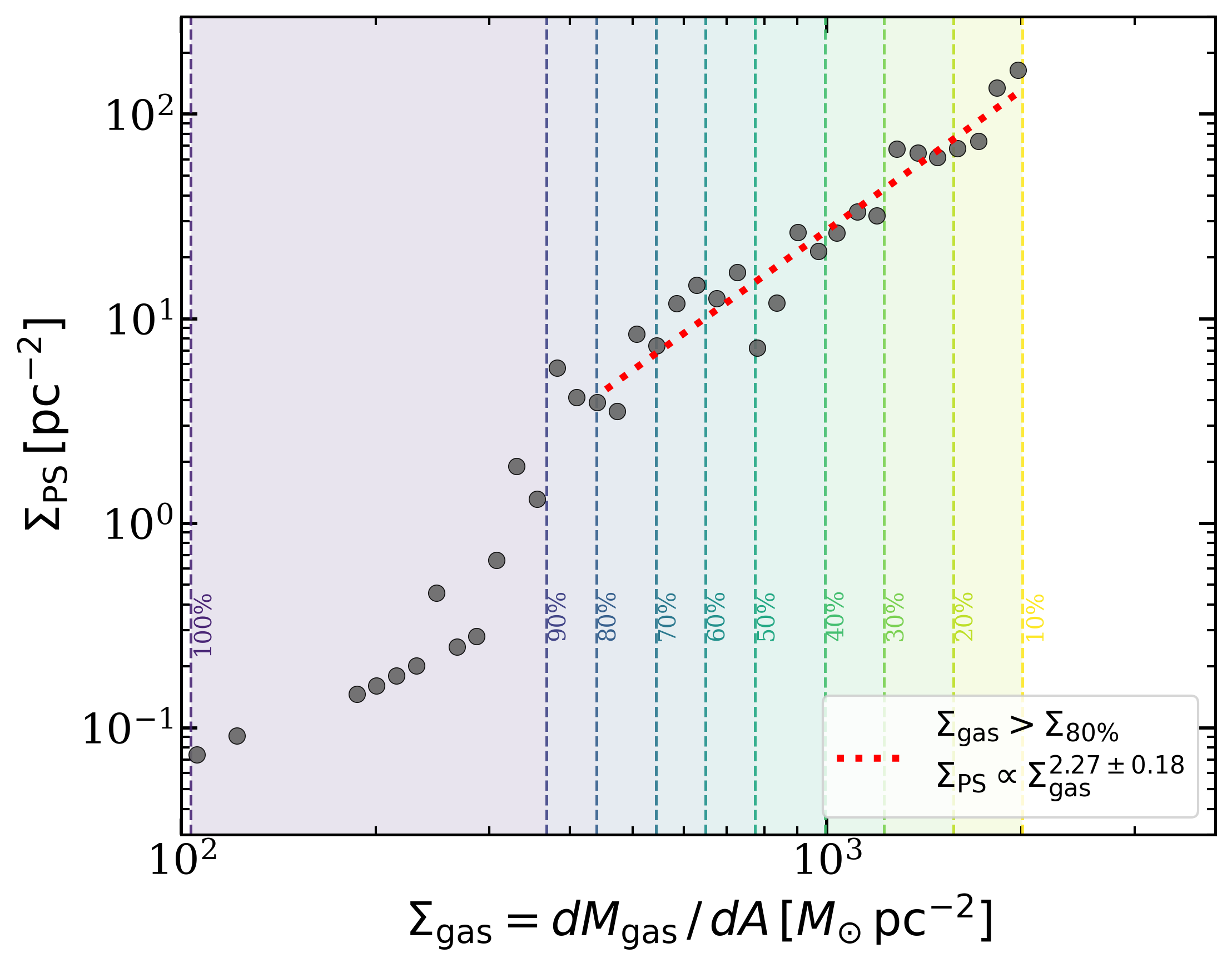}
    \caption{Differential star formation law ($\Sigma_{\rm PS} = dN_{\rm PS}/dA$ 
    vs. $\Sigma_{\rm gas} = dM_{\rm gas}/dA$) for the Orion~A cloud. The red dotted line corresponds to power-law fits of the form $\Sigma_{\rm PS} \, \propto \, \Sigma_{\rm gas}^{2.27\pm 0.18}$ in the range above the column density contour where the number of protostars has reached $80 \%$ of the total, $ \Sigma_{80\%}=439 \, M_{\odot}\, {\rm pc}^{-2}$.}    \label{fig:differential}
\end{figure}

Figure \ref{fig:differential} shows the resulting differential star formation relation, $\Sigma_{\rm PS}$ versus $\Sigma_{\rm gas}$. The vertical shaded regions indicate the differential column density ranges corresponding to the same cumulative protostar fractions. The dotted red line shows the power-law fit $\Sigma_{\rm PS}\propto\Sigma_{\rm gas}^{2.27\pm0.18}$, performed over the differential bins associated with cumulative contours enclosing at least 80\% of the catalogued protostars.

Two features of Fig. 7 are worth emphasizing. First, protostellar column densities are already non-zero at differential gas column densities slightly above 100~$M_\odot$~pc\alamenos2, consistent with previous results \citep{Lada+10, Evans+14}. Second, $\Sigma_{\rm PS}$ increases substantially around $300-400~M_\odot,{\rm pc}^{-2}$, approximately the differential column density range corresponding to cumulative contours that enclose 80–90\% of the catalogued protostars.


While not exactly comparable, our $\Sigma_{80\%}\sim 400\ M_\odot\,{\rm pc}^{-2}$ is higher than previous threshold estimates of $\sim120\ M_\odot\,{\rm pc}^{-2}$. As noted in \S 3, use of the KP5 model rather than the calibration in \cite{Lombardi+14} does not make much difference. We also examined the difference between the protostar catalogs of \cite{Lombardi+14} and that of \cite{Grossschedl+19} which we use here. Our analysis uses the 188 Class 0/I sources identified by \citet{Grossschedl+19}, whereas \cite{Lombardi+14} used the 329 protostellar candidates from \citep{Megeath+12}. Although both catalogs rely on infrared photometry, they adopt different classification procedures, and the sample used by \citet{Lombardi+14} also includes flat-spectrum sources. Using the same extinction map of \citet{Lombardi+14}, we find that $80\%$ of the sources from \citet{Grossschedl+19} lie above $439\, M_\odot \,{\rm pc}^{-2}$, compared to $80\%$ of the sample from \citet{Megeath+12} which is found above $268\, M_\odot\,{\rm pc}^{-2}$. Similarly, we find $90\%$ of \citet{Megeath+12} and \citet{Grossschedl+19} above a column density of $110\,M_\odot\,{\rm pc}^{-2}$ and $368\,M_\odot\,{\rm pc}^{-2}$, respectively. This difference indicates that the adopted source selection contributes to the higher characteristic column density inferred here. We note that \citet{Pokhrel+21} also found that, at a given cumulative star formation rate, Orion A has column densities about a factor of two higher than most of the clouds in their sample (see their Figure 2a). Nevertheless, whether these differences reflect an intrinsically higher star formation ``threshold'' in Orion A or arise from sample selection, opacity variations, or other effects is beyond the scope of this paper.


Our main result here is the change in the behavior of the differential star formation relation and its contrast with the relation inferred from cumulative measurements. In particular, the differential behavior differs from that reported by \citet{Pokhrel+21} for most of their clouds, where the inferred $\Sigma_{\rm SFR}$ rises more slowly at high mean gas column densities. This comparison illustrates that the inferred form of the star formation relation depends sensitively on whether cumulative or differential measurements are used.



To explore the second case, which is to investigate the gas–protostellar relation on a structure-by-structure basis, by measuring the gas column density associated with each protostar, one can perform a dendrogram analysis \citep{Rosolowsky+08} to obtain the leaves (column density structures without further substructure) within a cloud and see whether a star formation law arises. For this purpose, we made use of the dendrogram analysis performed by \citet{Roman-Zuñiga+26}, and estimate the gas and stellar column densities only at the leaves of the dendrogram that contain protostars in them. The dendrogram was computed using a minimum intensity contour of $A_V = 7$, a minimum contrast of $\Delta A_V = 1$, and a minimum structure size of 100 pixels \citep[see ][for details on the method]{Roman-Zuñiga+26}.

\begin{figure}
    \centering
    \includegraphics[width=\columnwidth]{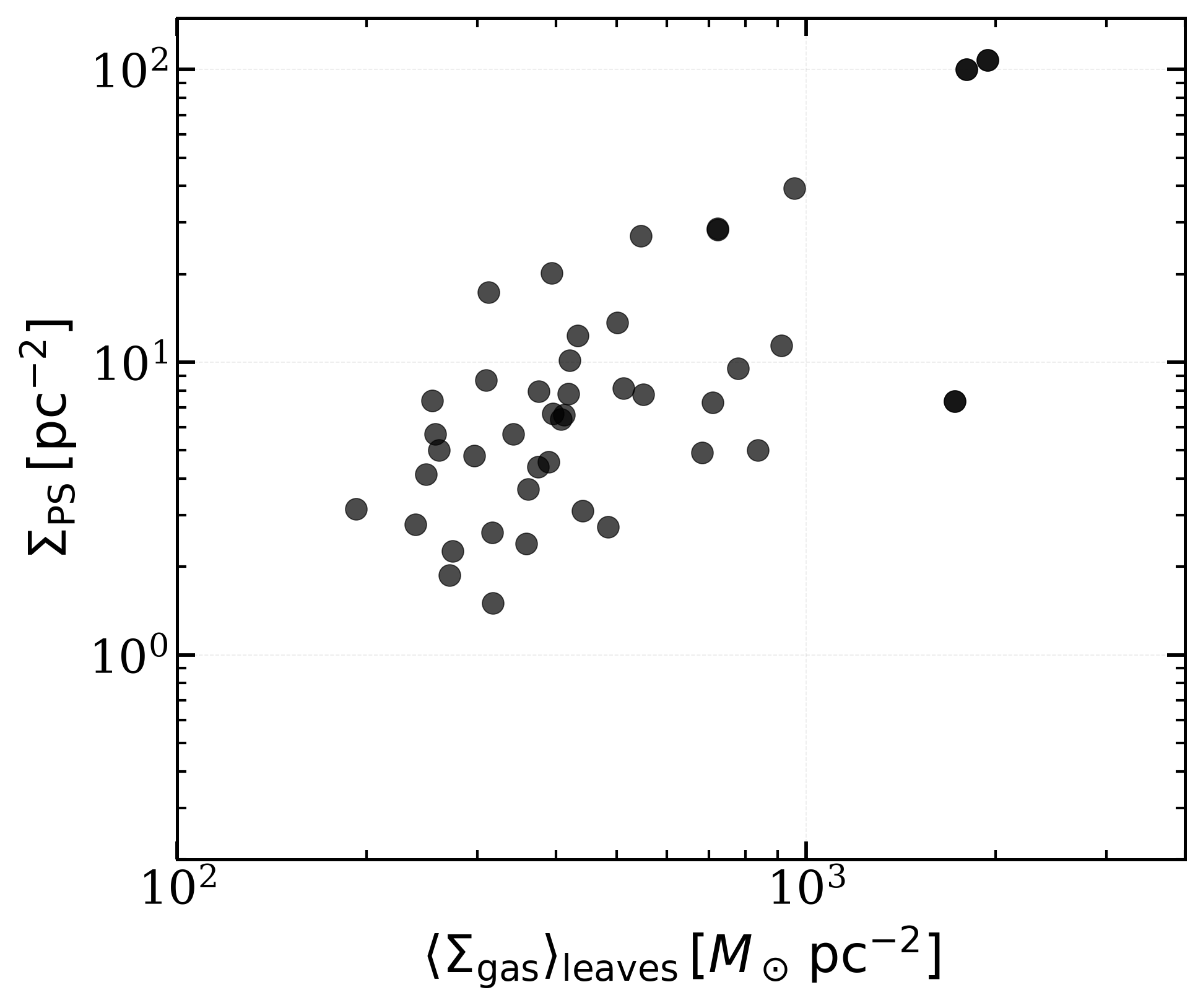}
  \caption{Column density of protostars, vs. gas mass column density $\langle \Sigmagas\rangle_{\rm leaves}$ of the leaves as found in the dendrogram analysis
 of the Orion~A cloud as performed by \citet{Roman-Zuñiga+26}.
 Notice that the column density of protostars varies substantially for leaves with similar column densities. This is particularly relevant in the denser regions of the cloud, where the three denser clumps, located at the vicinity of the Orion Nebula Cluster, exhibit column densities of protostars that differ more than one order of magnitude. 
}
\label{fig:SigGAS_SigYSO_leaves}
\end{figure}

Figure~\ref{fig:SigGAS_SigYSO_leaves} shows the resulting relation $\Sigma_{\rm PS}$--$\langle\Sigma_{\rm gas}\rangle_{\rm leaves}$, where the subindex indicates that the corresponding column density is the average over the leave of the dendrogram. Two points are immediately evident. First, the dynamic range in gas column density spans less than one order of magnitude, making it difficult to infer any meaningful power-law behavior,
although there is a general trend of more protostars formed at higher column densities.
Second, at a given gas column density, the inferred protostellar column density exhibits substantially more scatter, approaching one order of magnitude\footnote{A similar behavior is seen in the analysis of \citet[][their Fig.~9]{Gutermuth+11}.}. This scatter is just a lower-limit, since starless leaves, i.e., those leaves found by the dendrogram analysis with no stars, are not plotted. These results indicate that local column density alone does not uniquely determine the star formation activity.

As can be seen, these alternative approaches therefore do not necessarily provide stronger constraints on the physics of star formation. Rather, they reinforce the broader difficulty of inferring local star formation laws from column density correlations alone. One can thus raise the broader question,  what is wanted from a star formation ``law''? In some cases, developing a ``sub-grid'' model for larger-scale simulations of star formation in molecular clouds and galaxy evolution is desired.  For this purpose, many different formulations can suffice, calibrated by observations \citep[e.g., ][]{Kennicutt98, Bigiel+08, Kennicutt_DeLosReyes21}, and a cumulative relation could be ideal if applied to the needed scale. However, it has become increasingly clear that relying only on a column density criterion may not be sufficient given the importance of feedback in the destruction of the molecular gas \citep[e.g.,][]{Schruba+10}. In addition, star formation may depend also on gas inflows, angular momentum transport, shear, and cloud morphology. In particular, filamentary structure can strongly influence the rate of fragmentation and the efficiency of star formation \citep[e.g.,][]{Hartmann_Burkert07, Kuznetsova+15, Zamora-Aviles+26}. Whether a relation based solely on projected column densities can capture all of these effects remains uncertain, so further diagnostics incorporating other properties as the velocity field may ultimately provide more direct insight into the underlying physical processes.\\

A final word must be said related to the mass-size relation. We found that \citet{Pokhrel+21} results are strongly influenced by the relation $M\propto r$. Although such scaling can arise in collapsing spherical configurations with $\rho \propto r^{-2}$, which have been proposed to behave as attractors in gravitational collapse \citep[e.g.][]{Gomez+21} regulating the star formation law of clouds in numerical simulations \citep{Zamora-Aviles+25}, we do not interpret the present results in that framework. The structures considered here correspond to molecular clouds, whose observed morphology is predominantly filamentary on a wide range of scales \citep[e.g.][]{Andre+14}. { In fact, parsec-scale cores embedded in molecular clouds have been observed to exhibit mass-size relations close to $M\propto r$ \citep{Peretto+23}\footnote{ Although these authors also interpret this result as isothermal spheres, in reality an important fraction of their clumps exhibit filamentary structure.}.} This indicates that such scalings are not unique to spherical configurations \citep[as in the case of the isothermal sphere, see][]{Gomez+21, Peretto+23} but can naturally arise in filamentary, self-gravitating structures. In this context, the observed mass--area relation is best understood as a consequence of the internal structure of molecular clouds, rather than as evidence for a spherical isothermal attractor.

\section{Conclusions}\label{sec:conclusions }


We have explored the use of cumulative measurements to infer a relation between gas column density and the star formation rate column density, and compared
it to other, non-cumulative methods. Our main conclusions are as follows:

\begin{enumerate}

\item The saturation of the cumulative number of protostars produces a misleading impression of the star formation rate at low column densities. The resulting $\Sigma_{\rm SFR}$ is primarily controlled by the area of the region being considered.

\item The relation between the cumulative gas mass $M_{\rm gas}$ within a given area $A$ determines 
the variation of $\langle \Sigma_{\rm gas} \rangle = M_{\rm gas}/A$. In turn, at low column densities, where the cumulative number of protostars saturates, the 
variation of $M_{\rm gas}(A)$ controls the form
of the inferred star formation relationship. For 
$M_{\rm gas} \propto A^{1/2}$, natural for filamentary structures, this leads to $\Sigma_{\rm SFR} \propto \langle\Sigma_{\rm gas}\rangle^{2}$.

\item To illustrate the above points, we performed a detailed analysis of the gas and protostellar distributions in the Orion A molecular cloud. We show that $M_{\rm gas}$ is roughly proportional to $A^{1/2}$. Further, we show that this indeed results in $\Sigma_{\rm SFR} \propto \langle\Sigma_{\rm gas}\rangle^2$ at low column densities. In addition, adopting the method of \cite{Pokhrel+21} to estimate the free-fall time $\tauff$, we find that the ``efficiency of star formation per $\tauff$'' is approximately constant.
However, this constancy arises in the regime where lowering the contour adds substantial area and gas mass but relatively few additional protostars. Thus, the finding of \cite{Pokhrel+21} that $\eff \sim {\rm cst}$,  arises from the cumulative nature of the measurements and the structure of the cloud.

\item We also analyzed the star formation relation in Orion A using differential measurements. Consistent with several previous studies, the differential analysis indicates higher star formation rates at higher gas column densities, in contrast to the behavior inferred from cumulative measurements. The characteristic differential column densities of $300{-}400~M_\odot\,{\rm pc}^{-2}$ are a factor of $\sim2.5$ higher than values commonly associated with the so-called star formation threshold in nearby clouds \citep[e.g.,][]{Evans+14}. However, whether this difference in the $\SigmaSFR$ vs. $\Sigmagas$ relative to other clouds is due to different dust opacities or 
some other effect(s) must be the subject of
future work.
\end{enumerate}

All in all, the diversity of single-cloud star formation relations reported in the literature may therefore reflect variations in cloud structure and observational methodology, rather than intrinsic differences in the physics of star formation.

Our results highlight the need for caution when interpreting star formation laws derived from cumulative measurements and suggest that a proper understanding of cloud structure and observational biases is essential for uncovering the physical processes governing star formation.

\section*{Acknowledgements}

KGD acknowledges a Ph.D. scholarship from Secretaría de Ciencia, Humanidades, Tecnología e Innovación (SECIHTI).
JBP acknowledges the financial support from  {\it Programa de Apoyo a Proyectos de  Investigación, Innovación y Tecnología} (PAPIIT) from {\it Dirección General de Asuntos del Personal Académico} (DGAPA) at the Universidad Nacional Autónoma de México, UNAM-DGAPA-PAPIIT grant number IN110026.
CRZ acknowledges support from project UNAM-DGAPA-PAPIIT IN107226.
This work made use of dedicated computing resources developed and maintained by the IRyA's Computing Department. The authors gratefully acknowledge the contributions of Daniel Díaz-González, Miguel Espejel, Alfonso Ginori González, and Gilberto Zavala.
In addition, we acknowledge the support of the IRyA Library. In particular, we thank Leonardo Arroyo for providing bibliographic resources that contributed to this work.
Finally, the authors gratefully acknowledge the support of the IRyA Outreach personnel. In particular, we thank René Ortega for his assistance in the communication and dissemination of this work.

%
%
%

\section*{Data Availability}

The YSO catalog for Orion A is available from a public repository, as described in the cited source. The HP2 map is already available in a public repository, as described in the corresponding cited sources.



\bibliographystyle{mnras}
\bibliography{MisReferencias} 





\bsp	
\label{lastpage}
\end{document}